\documentclass[sigconf,nonacm]{acmart}

\makeatletter
\gdef\@ACM@checkaffil{}
\makeatother
\copyrightyear{2026}
\acmYear{2026}
\setcopyright{cc}
\setcctype{by}
\acmConference[DAC '26]{63rd ACM/IEEE Design Automation Conference}{July 26--29, 2026}{Long Beach, CA, USA}
\acmBooktitle{63rd ACM/IEEE Design Automation Conference (DAC '26), July 26--29, 2026, Long Beach, CA, USA}
\acmDOI{10.1145/3770743.3804022}
\acmISBN{979-8-4007-2254-7/2026/07}

\usepackage{algorithmic}
\usepackage{graphicx}
\usepackage{textcomp}
\usepackage{xcolor}
\usepackage{fancyhdr}
\usepackage{multirow}
\usepackage{amsthm}
\usepackage{subcaption}

\usepackage{hyperref}

\usepackage{tikz}
\definecolor{myblue}{RGB}{235,235,235}
\definecolor{circleColor}{RGB}{0,0,0}
\newcommand*\circled[1]{\tikz[baseline=(char.base)]{
            \node[shape=circle,thin,draw=circleColor, minimum size=3mm, inner sep=0pt] (char) {#1};}}
\AtBeginDocument{%
  }

\begin{document}

\title{RAGNMP: Leveraging Elimination Tree to Accelerate
RAG with Near-Memory Processing}

\author{Dan Chen$^{1}$, Huize Li$^{2}$, Zhaoying Li$^{1}$, Huiying Lan$^{3}$,
Xiang Liu$^{1}$, Zerui Li$^{1}$, Dan Wu$^{1}$, Bin Gao$^{1}$, and Tulika Mitra$^{1}$}

\email{danchen@nus.edu.sg, huizeli55@gmail.com, zhaoying@comp.nus.edu.sg, huiying.lan93@gmail.com}
\email{{liu.xiang, zerui.li}@u.nus.edu, {danwu20, bingao, tulika}@comp.nus.edu.sg}

\affiliation{
  \institution{$^{1}$School of Computing, National University of Singapore, Singapore, $^{2}$University of Central Florida, $^{3}$Lumai Ltd}
}

\begin{abstract}
Retrieval-Augmented Generation (RAG) enhances Large Language Models (LLMs) by integrating information retrieval from knowledge databases, significantly improving the generated results' accuracy, relevance, and contextual richness. An in-depth analysis of RAG reveals that its diverse operations are primarily constrained by memory bottlenecks. The diversity and continual evolution of RAG algorithms further increase system design complexity. In this paper, we introduce RAGNMP, a general-purpose Near-Memory Processing (NMP) accelerator  designed for RAG. Specifically, we first propose an enhanced and quantified elimination tree variant that simultaneously explores data placement, task parallelism, and pipelining to better support RAG workloads on NMP architectures. It also remains adaptable to algorithm changes in RAG. We further propose a general-purpose NMP architecture with a flexible processing unit that efficiently supports diverse memory-bound operations in RAG. Experimental results show that RAGNMP outperforms the state-of-the-art RAG system and accelerator.

\end{abstract}

\maketitle

\section{Introduction}

Retrieval-Augmented Generation (RAG) integrates the ability to retrieve information from knowledge databases with the strengths of pre-trained models, which shows higher question-answering accuracy than the traditional Large Language Models (LLMs)~\cite{Back1_QA,Back2_CG,Back3_CC}. RAG can be divided into two phases: retrieval and generation. The retrieval phase provides rich and relevant information based on prompts. The generation phase utilizes this enriched information to produce more accurate and contextually appropriate outputs.

In the above execution process, RAG is constrained by memory bottlenecks overall. Specifically, the retrieval phase, involving extensive vector searches, is memory-bound with low arithmetic intensity. The generation phase includes the compute-bound fully connected layer and the memory-bound attention layer. The execution time of the attention layer is more than half of the total execution time with a large batch size. Each request involves different KV matrices accessed in the attention layer, which results in low arithmetic intensity. In summary, RAG is limited by the memory bottleneck. We provide an in-depth analysis in Section~\ref{MBAnalysis}.

Near-Memory Processing (NMP)~\cite{Newton, MetaNMP, RecNMP} is a promising technique to overcome memory bottlenecks by integrating processing units near the data storage. This integration can minimize the data movement between memory and processor, providing high bandwidth, low latency, and low energy consumption. However, algorithms in RAG have rapidly evolved in recent years~\cite{SpecPIM, ANNA}. The NMP system should be adaptable for the updated algorithms, instead of redesigning one for each new algorithm. In addition, the two phases in RAG differ significantly in their memory and compute characteristics. Processing unit within the NMP architecture needs to efficiently support the different operations involved in both phases. Unfortunately, existing research ~\cite{DBLP:conf/asplos/HeoLCCLHK0P24,AttAcc,DBLP:conf/asplos/SeoNHKKPKP0SWCK24,HeterRAG} either focuses on LLM acceleration or specific algorithms within RAG, lacking such generality.

\begin{figure}[!t]
\centering
\centerline{\includegraphics[width=0.8\linewidth]{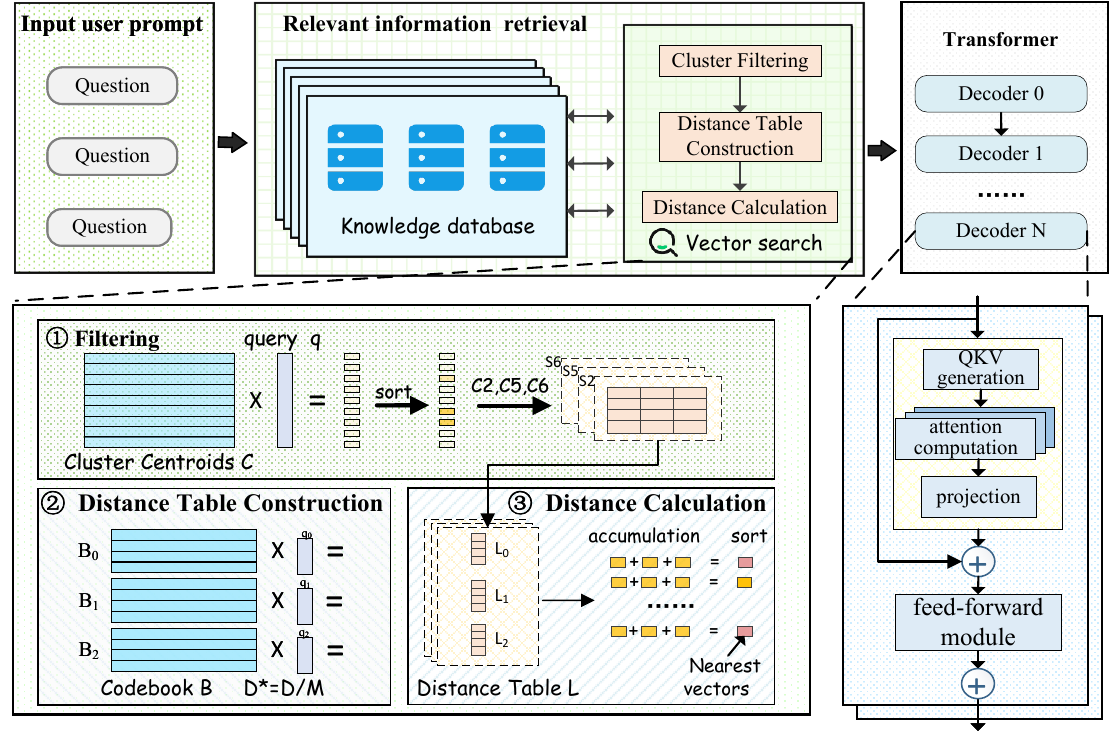}}
\vspace{-1.5em}
\caption{Illustration of the RAG model.}
\label{ragBac}
\vspace{-5mm}
\end{figure}

To address these challenges, we introduce RAGNMP, a general-purpose NMP accelerator designed for RAG. On the software side, we extend the traditional elimination tree by introducing a quantified and enhanced variant that better captures the complex task dependencies of RAG workloads. This variant simultaneously facilitates data placement, task parallelism, and pipelining on the NMP architecture, while retaining generality across algorithm changes in RAG. 
On the hardware side, we design a general-purpose NMP architecture to efficiently support RAG. The proposed NMP processing unit is customized to efficiently execute various memory-bound operations in RAG. This unit supports two distinct execution modes, independent parallelism and dependent parallelism, selected dynamically based on the operation characteristics.

Our main contributions are summarized as follows:
\begin{itemize}
\item We analyze the primary performance bottleneck in RAG, identifying it as memory-bound, and discuss the necessity of near-memory processing to accelerate RAG.

\item We introduce an elimination tree variant to simultaneously explore data placement, task parallelism, and pipelining for RAG in NMP architectures. It also remains general to algorithm changes within RAG.

\item We propose a near-memory processing architecture equipped with flexible processing units to enable efficient
execution of different operations within RAG.

\item  Experimental results demonstrate that RAGNMP outperforms the existing state-of-the-art RAG system and accelerator, and exhibits generality.
\end{itemize}

\section{Background and Motivation}
\subsection{Preliminaries}

As illustrated in Figure~\ref{ragBac}, upon receiving a user's question, RAG initially issues a retrieval request to fetch the most semantically relevant documents from the knowledge database, 
using Approximate Nearest Neighbor Search~(ANNs)~\cite{ANNA}. Subsequently, RAG integrates the content of the retrieved documents with the original user request to create a new prompt. This prompt is then fed into the LLMs to generate higher-quality responses.

\subsubsection{Retrieval Phase}
ANNs identifies the most relevant vectors by comparing query vectors with those in a vector database. Among mainstream approaches, quantization-based~\cite{QB} and graph-based~\cite{GB} methods are widely used. This work focuses on quantization-based ANNs, though RAGNMP can also accelerate graph-based variants. In quantization-based ANNs, vectors are clustered (e.g., via K-means), and each cluster has a centroid. Codebook-based compression~\cite{QB} is used to minimize storage overhead. During retrieval, the system first performs filtering by computing distances between the query and centroids to select candidate clusters. It then constructs a distance table by computing distances between the query and codebook entries, followed by distance calculation, where compressed vectors in selected clusters are scanned. By looking up the values in the distance table for all indices in each compressed vector, the distance is obtained by aggregating these results. It then finds the k nearest vectors to the query vector. In the above procedure, the filtering step involves matrix-vector multiplication (GEMV) and sorting; distance table construction involves GEMV; and distance calculation includes table lookup, accumulation, and sorting.

\subsubsection{Generation Phase}

The LLM model receives the enhanced prompt, starting with a prefill step that processes the input prompt to understand the current context. This is followed by the decoding step, where the model autoregressively generates a new token, repeatedly iterating until it produces the end-of-sequence token. Both the prefill and decoding steps use  the same decoder.
The decoder comprises multi-head attention and feed-forward (FF) blocks. The multi-head attention blocks comprise three main components: the QKV generation layer, the attention layer, and the projection layer. The QKV generation layer generates the Query (Q), Key (K), and Value (V) matrices, each of which encapsulates specific aspects of the information from each input token. The attention layer consists of multiple independent heads that compute contextual representations between tokens, enabling the model to focus on different aspects of the input sequence in parallel. The projection layer, also a fully connected layer, transforms the output of the attention layer into the desired dimensionality, facilitating downstream processing.

\subsection{Memory Bottlenecks in RAG}\label{MBAnalysis}

\begin{figure}[!t]
\centering
\vspace{-1.2em}
\centerline{\includegraphics[width=0.85\linewidth]{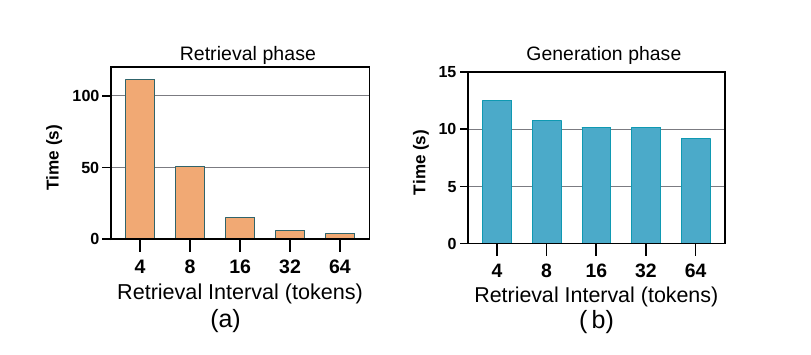}}
\vspace{-1.9em}
\caption{(a) Execution time of the retrieval phase on Intel(R) Xeon(R) Gold 5117 CPU. (b) Execution time of the generation phase on NVIDIA A100 GPU.}
\label{RAGTime}
\vspace{-1.9em}
\end{figure}

\subsubsection{Runtime analysis}

We first analyze the time consumed by the two phases within the RAG system. The generation phase runs on the GPU, while the retrieval phase is executed on the CPU due to its large knowledge storage demands. Figure~\ref{RAGTime} shows the execution time of the two phases at different retrieval intervals, using a configuration of 512 input tokens and 2048 output tokens. Retrieval interval refers to how frequently retrieval is triggered during token generation (e.g., every N tokens). As the retrieval interval increases, we observe that the proportion of execution time consumed by retrieval gradually decreases while generation time grows accordingly. Specifically, the retrieval phase accounts for 82.52\% of total execution time when the retrieval interval is 8, dropping to 60.07\% at retrieval interval 16, and further down to 38.25\% at retrieval interval 32. Both the retrieval and generation phases take up substantial execution time. This observation highlights the need for careful execution optimization of both phases. Meanwhile, the time distribution between retrieval and generation varies widely with the retrieval interval, implying that allocating more hardware resources to the dominant phase can further improve system performance.

\subsubsection{Performance bottleneck analysis}
We further investigate the operation time overhead in both phases and analyze the performance characteristics of these operations using the roofline model~\cite{roofline}. 

\begin{figure}[!t]
\centering
\centerline{\includegraphics[width=0.85\linewidth]{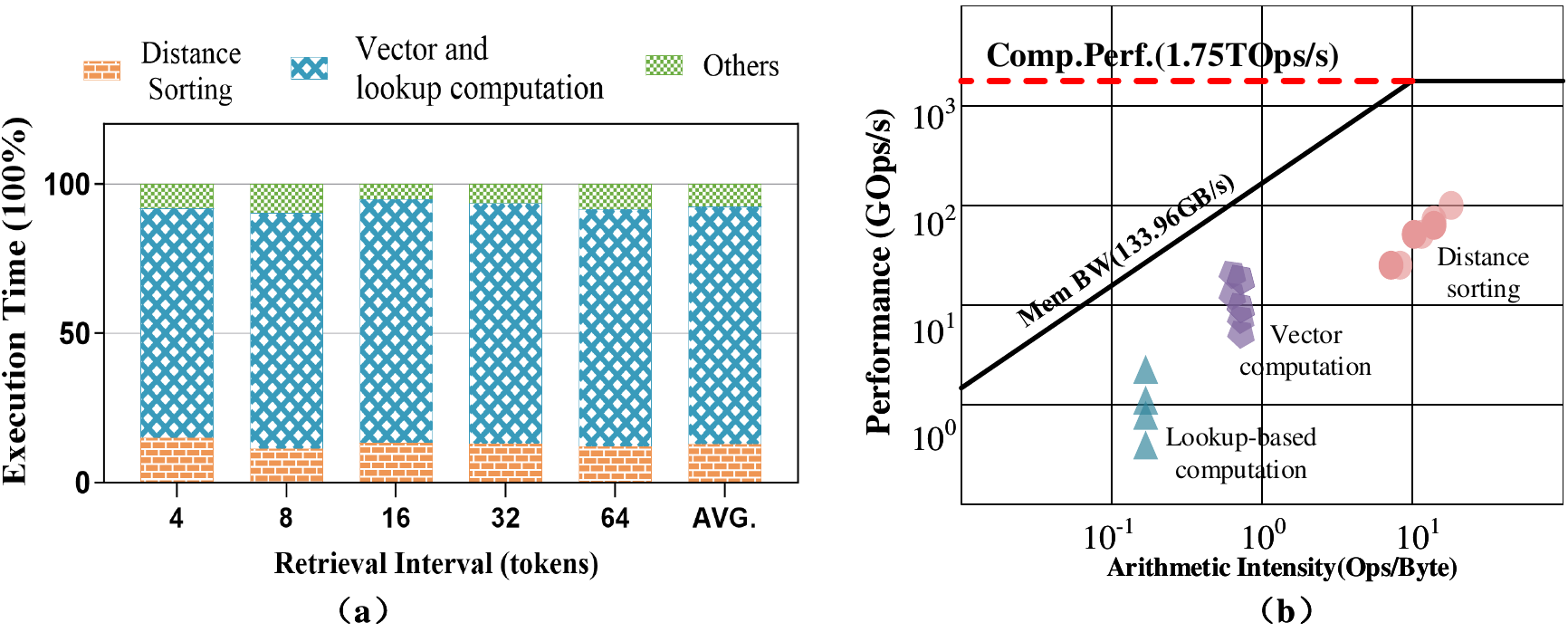}}
\vspace{-1em}
\caption{Performance characteristics of the retrieval phase. (a) Execution time breakdown. (b) Roofline analysis on CPU.}
\label{AnnsAnalysis}
\vspace{-1.5em}
\end{figure}

\begin{figure}[!t]
\centering
\centerline{\includegraphics[width=0.85\linewidth]{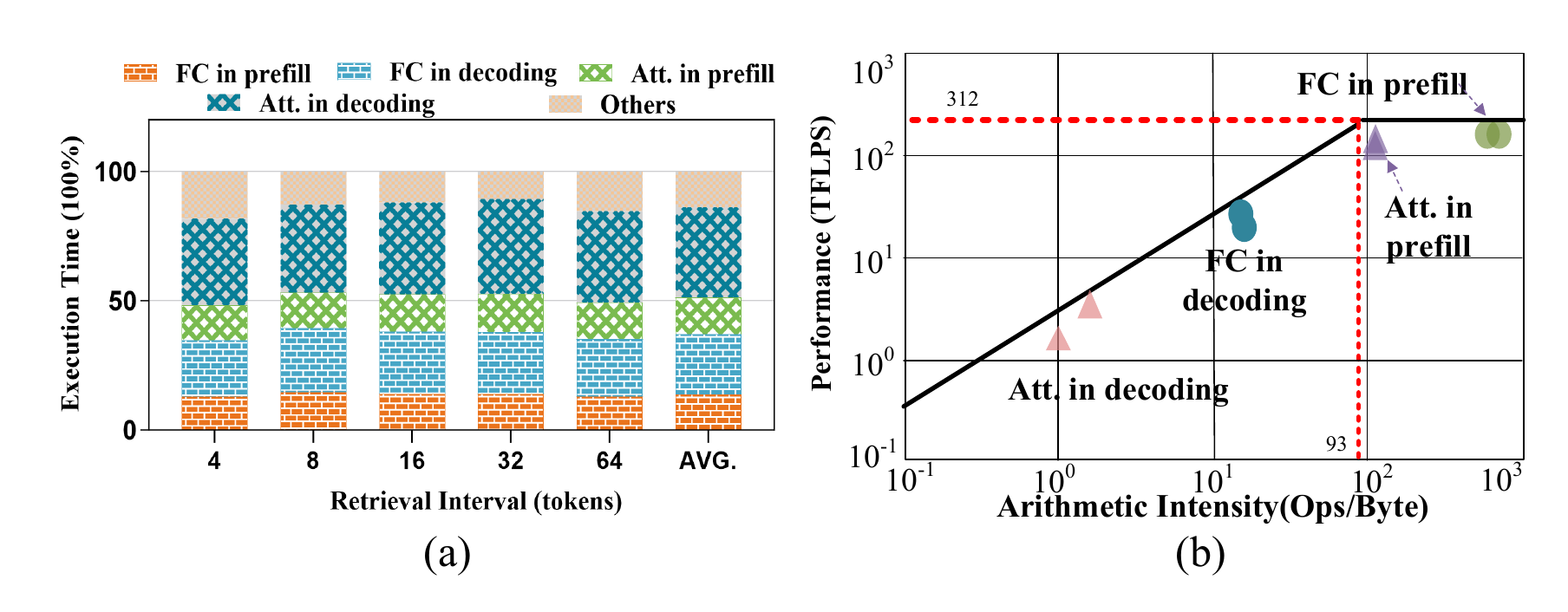}}
\vspace{-1.8em}
\caption{Performance characteristics of the generation phase. (a) Execution time breakdown. (b) Roofline analysis on GPU.}
\label{LLMAnalysis}
\vspace{-1.5em}
\end{figure}

\textbf{Retrieval Phase:} Figure~\ref{AnnsAnalysis}~(a) illustrates the time breakdown of different operations in the retrieval phase. Figure~\ref{AnnsAnalysis}~(b) further shows the roofline model of these operations. Vector computation accesses a large number of high-dimensional vectors and has an arithmetic intensity of about 0.78 operations per Byte.  Lookup-based computation accesses codebooks and compressed vector data, with an arithmetic intensity of approximately 0.21 operations per Byte. Both vector and lookup-based computations are memory-bound. Conversely, distance sorting is compute-bound with a high arithmetic intensity of 10.56 operations per Byte. It only involves intermediate result access generated by vector and lookup-based computations, and  constitutes only 12.87\% of the total time.

\textbf{Generation Phase:} Figure~\ref{LLMAnalysis}~(a) shows the time breakdown of operations in the generation phase. The fully connected (FC) and attention layers dominate execution time, accounting for 37.08\% and 49.06\%, respectively. Figure~\ref{LLMAnalysis}~(b) presents the corresponding roofline analysis. In the prefill stage, FC layers are compute-bound with an arithmetic intensity of 891.57 ops/Byte, while in the decoding stage they become memory-bound with an intensity of 13.12 ops/Byte, contributing 36.85\% and 63.15\% of total FC time, respectively. Attention layers show a similar trend: the prefill stage is compute-bound (125.63 ops/Byte) and contributes 28.76\% of attention time, whereas the decoding stage is memory-bound (1.89 ops/Byte) and dominates with 71.24\%.

In summary, the primary bottleneck in the retrieval phase is memory-bound. Similarly, the decoding stage, which constitutes a significant part of the LLM model generation phase, is also memory-bound. Consequently, the main time overhead of RAG is predominantly determined by memory-bound operations.

\section{Overview of RAGNMP}

\subsection{The Potential of Elimination Trees}\label{EMatrixPotential}
\begin{figure}[!t]
\centering
\centerline{\includegraphics[width=1\linewidth]{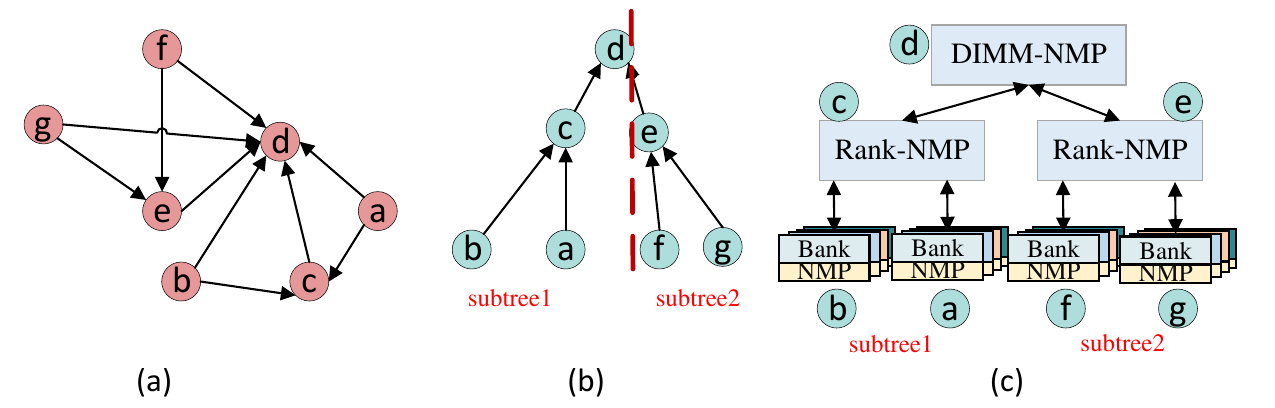}}
\vspace{-1.3em}
\caption{(a) A directed acyclic graph. (b) An elimination tree of (a). (c) The dataflow mapping of (b) on NMP architecture.}
\label{difference}
\vspace{-1.6em}
\end{figure}

Near-memory processing is a promising approach to alleviate the memory bottleneck in RAG systems. Existing NMP works~\cite{SpecPIM,DAGLLM2,H2LLM} for LLMs represent task dependencies using Directed Acyclic Graphs (DAGs). However, the irregular and complex structure of DAGs makes system optimization heavily dependent on manual design. Consequently, algorithm variations within RAG demand additional scheduling optimization.  In this paper, we introduce the elimination tree. It serves as a bridge that transforms task dependencies from an irregular DAG into a hierarchical tree-like structure, as illustrated in Figure~\ref{difference}. Such structure naturally aligns with the multi-level organization (banks, ranks, DIMMs) of NMP architectures, facilitating data flow mapping including data placement, task scheduling, and pipeline exploration while maintaining generality to algorithm variations in RAG.

Elimination tree is widely used to explore parallelism in high-performance data analysis~\cite{eliminationTree,3DLU}, e.g., LU factorization of nonsymmetric matrices. 
Given an $n \times n$ lower triangular matrix G, an elimination tree $E(G)$ of G is a tree structure with $n$ nodes. For an edge $(i, j)$ in the elimination tree, $j = min\{k | \ k > \ i \,\  g_{ki} \neq 0\}$, where $g_{ki}$ denotes the element in the row $k$ and column $i$ in matrix $G$. Note that the elimination tree must satisfy the following CONDITION.

\begin{itemize}
     
    \item CONDITION: For any three indices $i, j, k$, where $i < j < k$, if both $g_{ji} \neq 0$ and $g_{ki} \neq 0$, then $g_{kj} \neq 0$.
\end{itemize}

\begin{figure}[!t]
\centering
\centerline{\includegraphics[width=\linewidth]{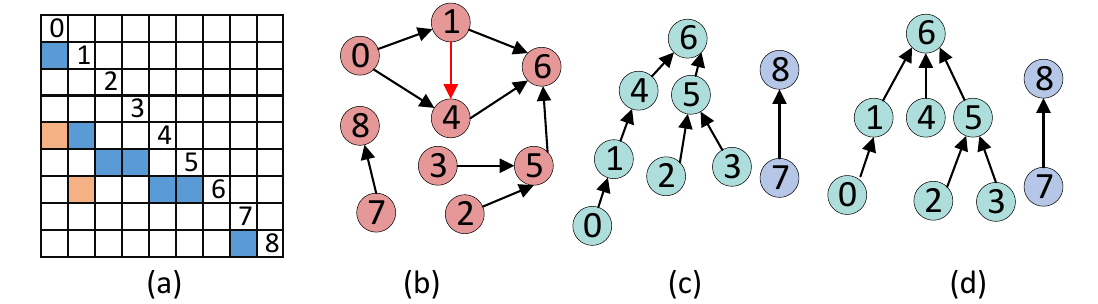}}
\vspace{-1em}
\caption{(a) A lower triangular matrix $L$, where the blue elements indicate the edges contained in the elimination tree, and the orange elements denote the edges that are eliminated. (b) The directed Graph $G(L)$ of $L$. (c) The elimination tree $E(L)$ of $L$. (d) The elimination tree obtained after deleting 1→4. }
\label{eliminationTree}
\vspace{-1.6em}
\end{figure}

Figure~\ref{eliminationTree}~(a) shows a standard lower triangular matrix that satisfies  the above CONDITION and Figure~\ref{eliminationTree}~(c) shows its elimination tree. The elimination tree has the following property:  \textit{In an elimination tree $E(G)$, if nodes $x$ and $y$ are children of $z$, $subE(x)$ and $subE(y)$ are sets of elements in the sub-tree rooted at $x$ and $y$, then there is no edge between the two sets}.

Based on this property, we can further exploit the parallelism inside the tree. Subtrees cut from the root node of an elimination tree can be viewed as relatively independent tasks that only have dependencies on the root node. Consider the example in Figure~\ref{eliminationTree}(c). 
Cutting from the root node, we can obtain two unrelated subtrees 
\circled{\scriptsize \textbf{0}} $\rightarrow$\circled{\scriptsize \textbf{1}} $\rightarrow$\circled{\scriptsize \textbf{4}} $\rightarrow$\circled{\scriptsize \textbf{6}} and (\circled{\scriptsize \textbf{2}}, \circled{\scriptsize \textbf{3}})$\rightarrow$\circled{\scriptsize \textbf{5}}$\rightarrow$\circled{\scriptsize \textbf{6}}, which only affect \circled{\scriptsize \textbf{6}}.

\begin{figure}[!t]
\centering
\centerline{\includegraphics[width=0.75\linewidth]{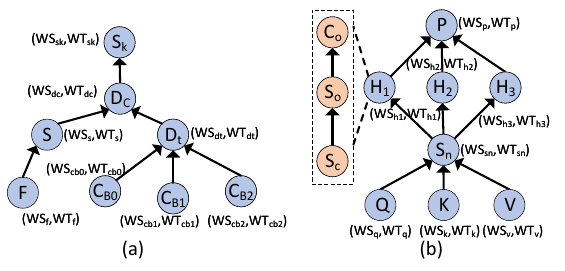}}
\vspace{-1.5em}
\caption{ Quantized elimination tree of (a) the retrieval phase and (b)  the attention layer in the generation phase. }
\label{EMatrix-Example}
\vspace{-1.7em}
\end{figure}

\subsection{A Variant of the Elimination Tree}\label{EMForRAg}

\textbf{Overcoming Shortcomings}: The generation of elimination trees requires a strict condition. When this condition is violated, essential dependencies may be lost. For instance, removing \circled{\scriptsize \textbf{1}}$\rightarrow$\circled{\scriptsize \textbf{4}} in Figure~\ref{eliminationTree}~(b) breaks the condition, and the resulting tree in Figure~\ref{eliminationTree}~(d) incorrectly treats \circled{\scriptsize \textbf{0}} and \circled{\scriptsize \textbf{4}} as independent. RAG tasks do not satisfy this condition. In the LLM generation phase (Figure~\ref{EMatrix-Example}~(b)), a multi-head attention task depends on QKV generation, which consists of three parallel tasks: Query (Q), Key (K), and Value (V). All must finish before attention can proceed, requiring synchronization. However, the elimination tree connects synchronization only to the first attention head, ignoring others. To address this, we identify such missing dependencies during tree construction. If two dependent tasks appear independent, we add the missing link to ensure that the elimination tree is correct.

\begin{figure*}[!t]
\centering
\centerline{\includegraphics[width=0.85\linewidth]{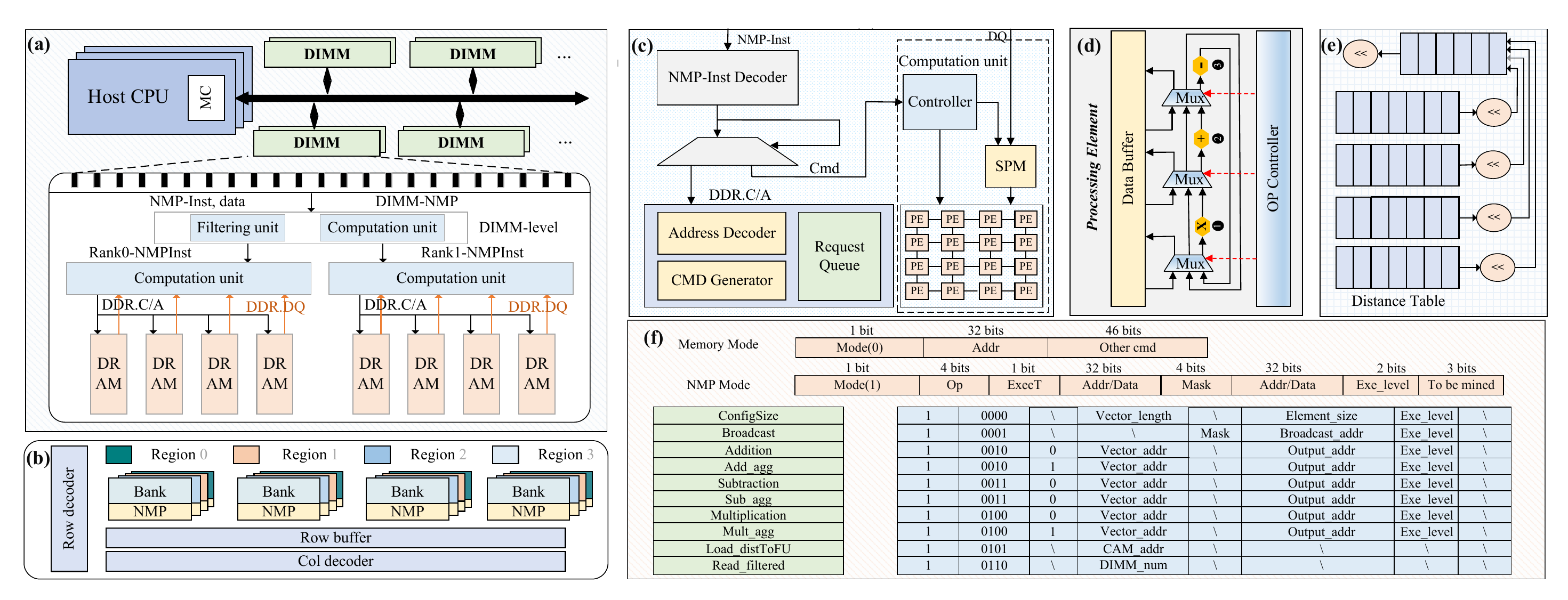}}
\vspace{-1em}
\caption{(a) Architecture of RAGNMP; (b) DRAM chip; (c) Components within bank,  the computation unit used  in bank, rank, and DIMM-level is the same; (d) Processing element; (e) Filtering unit; (f) RAGNMP instruction format.}
\label{RAGNMPArchitecture}
\vspace{-1.3em}
\end{figure*}

\textbf{Quantifying the Elimination Tree}: To facilitate task mapping onto the NMP architecture, we quantify the elimination tree by assigning each node a pair of weights ($WS$, $WT$). Here, $WS$ denotes the node’s required data storage, and $WT$ represents the total storage for the node and its subtree. Figure~\ref{EMatrix-Example}(a) and Figure~\ref{EMatrix-Example} (b) illustrate the quantized elimination trees for the retrieval phase and the attention layer in the generation phase, respectively.

\subsection{Data Flow Mapping} \label{DFMapping}

\textbf{\textit{Data Placement}}: Since different elimination trees are relatively independent from each other, they 
should be placed in separate DIMMs to minimize interference. The number of DIMMs allocated to each tree is based on their weight ratio. 
For tasks within the same elimination tree that are distributed across different DIMMs, data placement is still determined based on weight partitioning. The root's total weight $WT$ is divided by the number of DIMMs to obtain the average weight, denoted as $W_{ave}$.
Task assignment then proceeds from the root node according to the following rules:

\begin{itemize}
  \item If the current node's weight $WS$ is close to $W_{ave}$, this node is allocated independently to a single DIMM.
  \item Otherwise, the current node's total weight $WT$ is compared against $W_{ave}$:
  \begin{itemize}
    \item If $WT < W_{ave}$, the node and its entire subtree are assigned to a single DIMM.
    \item If $WT \geq W_{ave}$, select part of subtrees with total weight not exceeding $W_{ave}$ and co-assign them with the parent to a single DIMM.
  \end{itemize}
  \item Repeat the above process for unassigned nodes.
\end{itemize}

Let's use Figure~\ref{EMatrix-Example}(a) as an example to assign it across three DIMMs, assuming that the weight $S_k$ is close to $W_{ave}$ and $S_k$ is assigned to a single DIMM. Furthermore, assuming that the total weights of $D_c$, $S$ and $F$ are close to $W_{ave}$, these are assigned together in one DIMM, while the remaining nodes in another DIMM.

For task nodes assigned to the same DIMM, we prioritize placing nodes from the same subtree within the same rank. This placement strategy effectively minimizes data transfers across different ranks. In addition, most computations in RAG can be formulated as matrix–matrix/vector operations. When determining intra-node data placement, we distribute matrices across multiple memory banks in the same rank rather than co-locating them in a single bank, thereby exploiting bank-level parallelism to accelerate computation.

\textbf{\textit{DIMM-rank-bank Pipeline}}: From a high-level perspective, when both parent and child tasks in elimination tree are memory-bound, a pipeline can be formed across bank, rank, and DIMM levels. From a system implementation perspective, the execution level is easily determined by the data address: if the data spans multiple ranks, the computation is performed at the DIMM level; if it resides in different banks within the same rank, the rank-level unit is used; and if the data is confined to a single bank, the bank-level unit handles the task. This implementation enables efficient pipelining across levels while avoiding costly bank-to-bank communication.

\textbf{\textit{Optimization}}: As described in Section~\ref{MBAnalysis}, the frequency of the retrieval interval affects the time ratio between the retrieval and generation phases. We leverage this by adaptively allocating NMP resources. Assuming that a frequency $f_1$ corresponds to a balanced time ratio of 1:1 between retrieval and generation, then for any given retrieval interval frequency $f_x$, we allocate a fraction of $\frac{f_x}{f_x + f_1}$ the total NMP resources to the generation phase, and the rest to retrieval. This allocation is complementary to the elimination tree mapping used within each phase. Note that if this dynamic allocation leads to insufficient storage capacity in a phase, the allocation must fall back to satisfy the minimum data storage requirements.

\section{RAGNMP Architecture}\label{architecture}
The overall architecture of RAGNMP is shown in Figure~\ref{RAGNMPArchitecture}~(a). We customize a unified processing unit and place it at bank-, rank-, and DIMM-level to exploit different levels of parallelism.

\textbf{DRAM Chips:} At the DRAM chip level, we partition banks into distinct regions, as shown in Figure~\ref{RAGNMPArchitecture}~(b), enabling more efficient task allocation. Assigning an entire chip to a single task may leave it idle once the task is completed or blocked. By distributing a task’s data across multiple chips, we can host parts of several tasks on one chip, improving utilization. Moreover, partitioning reduces execution interruptions, as isolating data in separate regions prevents normal memory accesses from interfering with active tasks.

\textbf{Computation Unit:} The computation unit, shown in Figure~\ref{RAGNMPArchitecture}~(c), is designed to efficiently accelerate both the retrieval and generation phases. We adopt a 4×4 PE array inspired by CGRA and TPU architectures, well-suited for the vector operations in RAG. This structure enables efficient row-wise scheduling with independent vector execution and inter-row aggregation, balancing parallelism and coordination.  The control unit manages the PE (Figure~\ref{RAGNMPArchitecture}~(d)) in two modes: independent parallel mode for element-wise computations, where each PE row operates independently, and dependent parallel mode for GEMV-like operations, where multiple PE rows collaborate to produce the final result. This flexible design allows the computation unit to effectively accelerate both phases.

\textbf{Content Addressable Memory (CAM):} We consider CAM as a buffer of the computation unit. CAM provides key-value pair storage that can help quickly find the corresponding index results. In the retrieval phase, a distance table needs to be stored, and its key-value pairs can be very efficient to provide fast table lookup operations. For other operations, it can act as a standard data buffer. CAM can also be divided into multiple parts for multi-functional use simultaneously. Adopting CAM as a buffer can better assist the computation unit in accelerating memory-bound operations. 

\textbf{Filtering Unit:} In the retrieval phase, distance sorting constitutes a compute-intensive operation. Transferring all distance data to the host is inefficient, as most computed distances are not selected as nearest neighbors, resulting in unnecessary data transfer. To address this, we integrate a filtering unit at the DIMM level to perform preliminary filtering of distance data, ensuring that only a reduced subset is transferred to the host.  As shown in Figure~\ref{RAGNMPArchitecture}~(e), the filtering unit consists of a distance table and comparator.  The distance table uses Content Addressable Memory(CAM), which stores the indexes of the vectors and the corresponding distances.  We employ a multi-level design for the filtering unit, enabling parallel and efficient selection of the closest distances.

\textbf{Programming Interface:} The NMP instruction design in RAGNMP is shown in Figure~\ref{RAGNMPArchitecture}~(f). RAGNMP adopts a heterogeneous computational programming model as previous NMP works~\cite{MetaNMP, DIMMining}.  NMP instructions are explicitly marked in the code, which easily offloads them to the NMP side from the host processor. To efficiently support RAGNMP, we only need to encapsulate computations requiring NMP instructions within the RAG framework.

\textbf{HBM Extension:} HBM is another memory technology widely used for accelerating large models. The proposed hardware design can be easily extended to HBM-based architectures. Computation unit can be placed in both the top-level processing module and each bank-level processing module within the HBM stack. The filtering unit can be integrated into the top-level processing module.

\section{Evaluation}

\subsection{Experimental Setup}\label{setup}

\textbf{Simulation.} The basic configuration is summarised in Table~\ref{configuration}. We combine Ramulator~\cite{kim2015ramulator} and ZSim~\cite{sanchez2013zsim}, cycle-level accurate simulators, to evaluate the performance of RAGNMP.  We estimate cache area, energy consumption, and access latency using Cacti~\cite{cacti6.0}. We use Synopsys Design Compiler under the 22nm technology library to evaluate the integrated special units' area, energy consumption, and latency. Cacti-3DD~\cite{cacti-3dd} is used to evaluate the energy consumption of the DRAM device, and Cacti-IO~\cite{cacti-io} is employed to evaluate the energy consumption of off-chip I/O at the DIMM level.

\textbf{Methodology.} We compare RAGNMP with the following state-of-the-art designs. (1) SGLang~\cite{SGLang}: a high-performance LLM serving system used as the baseline. We add retrieval on the CPU side to SGLang, so the baseline is a CPU-GPU platform. (2) RAGCache~\cite{RAGCache}: A state-of-the-art RAG system with a customized multi-level caching system. (3)~Attacc~\cite{AttAcc}:  A NMP accelerator for the attention layer of LLM inference. (4) MemANNS~\cite{MemANNS}: it utilizes UPMEM’s NMP architecture to accelerate ANNs.  We set the retrieval interval as 16 in the experiment.

\begin{table}[t]
\centering
\small
\caption{Simulation parameters and configuration}
\begin{tabular}{|c|c|}
\hline
DRAM Module                                                      & \begin{tabular}[c]{@{}c@{}}DDR4-2400MHz 8GB, 64GB total size,\\ 4 Channels × 2 DIMMs × 2 Ranks,\\ 4KB row buffer size, FR-FCFS\end{tabular}         \\ \hline
\begin{tabular}[c]{@{}c@{}}DRAM Timing\\ Parameters\end{tabular} & \begin{tabular}[c]{@{}c@{}}tRCD=16, tCL=16, tRP=16, tRC=55,\\ tRRD\_S=4, tRRD\_L=6, tFAW=26,\\ tCCD\_S=4, tCCD\_L=6, tBL=4\end{tabular}              \\ \hline
\multicolumn{1}{|l|}{NMP Configuration}                          & \begin{tabular}[c]{@{}c@{}}Each computing unit is equipped\\ with 16 PEs, and each PE includes\\ a multiplier, adder, and subtractor.\end{tabular} \\ \hline
\end{tabular}
\label{configuration}
  \vspace{-1.1em}
\end{table}

\begin{table}[]
\centering
\caption{Models and datasets used in the evaluation.}
\begin{tabular}{cccccclllll}
\cline{1-6}
\multicolumn{1}{|c|}{Model}        & \multicolumn{1}{c|}{Layers} & \multicolumn{1}{c|}{Head} & \multicolumn{1}{c|}{\multirow{5}{*}{}} & \multicolumn{1}{c|}{\multirow{3}{*}{\begin{tabular}[c]{@{}c@{}}QA \\ datasets\end{tabular}}}        & \multicolumn{1}{c|}{MMLU}                                                                          &  &  &  &  &  \\ \cline{1-3} \cline{6-6}
\multicolumn{1}{|c|}{Mistral-7B}   & \multicolumn{1}{c|}{32}     & \multicolumn{1}{c|}{32}   & \multicolumn{1}{c|}{}                  & \multicolumn{1}{c|}{}                                                                               & \multicolumn{1}{c|}{\multirow{2}{*}{\begin{tabular}[c]{@{}c@{}}Natural \\ Questions\end{tabular}}} &  &  &  &  &  \\ \cline{1-3}
\multicolumn{1}{|c|}{LLaMA2-7B}    & \multicolumn{1}{c|}{32}     & \multicolumn{1}{c|}{32}   & \multicolumn{1}{c|}{}                  & \multicolumn{1}{c|}{}                                                                               & \multicolumn{1}{c|}{}                                                                              &  &  &  &  &  \\ \cline{1-3} \cline{5-6}
\multicolumn{1}{|c|}{Mixtral-8×7B} & \multicolumn{1}{c|}{32}     & \multicolumn{1}{c|}{32}   & \multicolumn{1}{c|}{}                  & \multicolumn{1}{c|}{\multirow{2}{*}{\begin{tabular}[c]{@{}c@{}}knowledge \\ database\end{tabular}}} & \multicolumn{1}{c|}{\multirow{2}{*}{Wikipedia}}                                                    &  &  &  &  &  \\ \cline{1-3}
\multicolumn{1}{|c|}{LLaMA2-70B}   & \multicolumn{1}{c|}{80}     & \multicolumn{1}{c|}{64}   & \multicolumn{1}{c|}{}                  & \multicolumn{1}{c|}{}                                                                               & \multicolumn{1}{c|}{}                                                                              &  &  &  &  &  \\ \cline{1-6}
\multicolumn{1}{l}{}               & \multicolumn{1}{l}{}        & \multicolumn{1}{l}{}      & \multicolumn{1}{l}{}                   & \multicolumn{1}{l}{}                                                                                & \multicolumn{1}{l}{}                                                                               &  &  &  &  & 
\end{tabular}
\label{modelAnddatasets}
\vspace{-2em}
\end{table}

\begin{figure}[!t]
\centering
\centerline{\includegraphics[width=\linewidth]{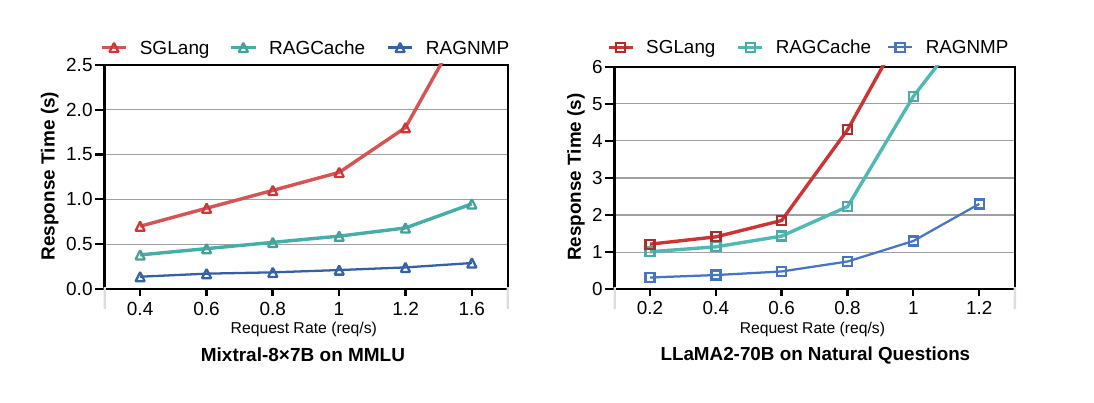}}
\vspace{-1.5em}
\caption{Response time of RAGNMP compared with SGLang, RAGCache.}
\label{responseTime}
\vspace{-1.5em}
\end{figure}

\textbf{Workloads.} The models and datasets used for the RAGNMP evaluation are shown in Table~\ref{modelAnddatasets}. We use the LLaMA 2 chat model~\cite{LLaMA} and the Mistral AI model~\cite{Mistral7B, MoE} to evaluate  RAGNMP. The knowledge database in this work is built based on Wikipedia and uses quantization and inverted file index (IVF) based ANNs to support vector search. We use the same QA datasets as RAGCache~\cite{RAGCache} as follows: (1) MMLU~\cite{MMLU}: is a multiple-choice knowledge benchmark where LLM outputs a label (A/B/C/D) for each question. (2) Natural Questions~\cite{naQ}: comprise anonymized queries from google search, and each question is provided with a reference answer.

\subsection{Response Time}\label{OverallPerfSec}

\begin{figure*}[!t]
\centering
\centerline{\includegraphics[width=0.9\linewidth]{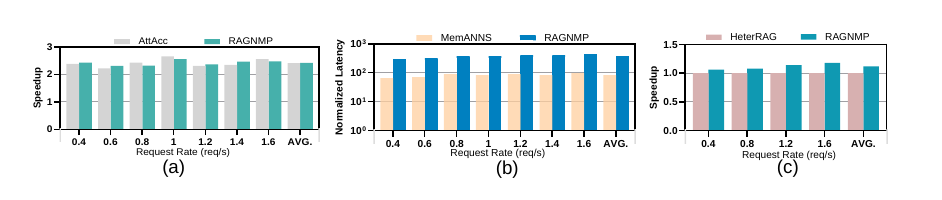}}
\vspace{-2em}
    \caption{(a) RAGNMP vs. AttAcc in generation (LLaMA2-70B, GPU-normalized). (b) RAGNMP vs. MemANNS in retrieval (CPU-normalized). (c) RAGNMP vs. HeterRAG on LLaMA2-70B.}
\label{compareOthers}
\vspace{-1.5em}
\end{figure*}

\begin{figure}[!t]
\centering

\begin{subfigure}[t]{0.48\linewidth}
    \centering
    \includegraphics[width=\linewidth]{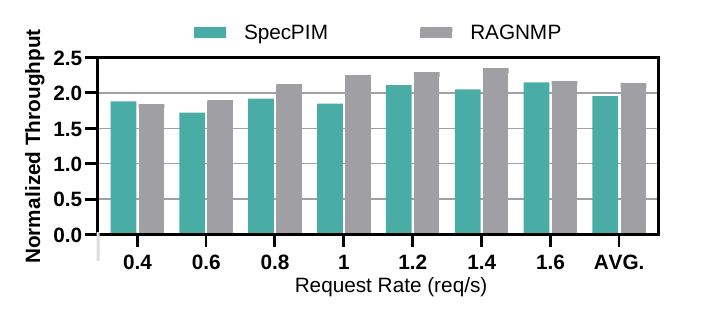}
    
    \vspace{-1em}
    {\footnotesize (a)}
\end{subfigure}
\hfill
\begin{subfigure}[t]{0.48\linewidth}
    \centering
    \includegraphics[width=\linewidth]{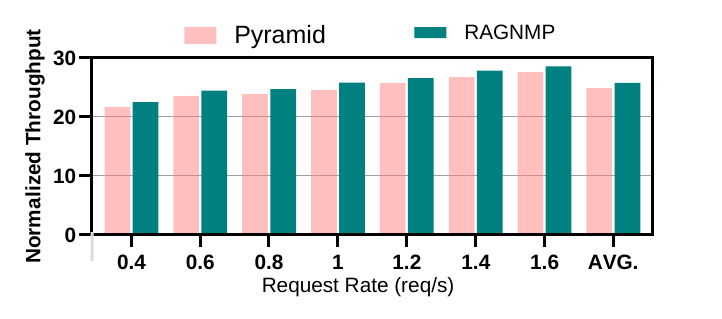}
    
    \vspace{-1em}
    {\footnotesize (b)}
\end{subfigure}

\vspace{-1em}
\caption{Performance of RAGNMP compared to (a) SpecPIM in speculative inference (with A100 GPU as baseline) and (b) Pyramid for graph-based ANNs (with CPU as baseline).}
\label{spec_and_ganns}

\vspace{-1.5em}
\end{figure}

  Figure~\ref{responseTime} depicts the response time comparison of RAGNMP with SGLang and RAGCache. The response time refers to the average time-to-first-token. RAGNMP is on average 6.27$\times$, 2.83$\times$ faster than SGLang and RAGCache, respectively. The retrieval phase is the upstream task of the generation phase. When the request rate is larger, the retrieval phase can easily become a system bottleneck. RAGNMP uses the advantage of NMP to provide higher memory bandwidth and parallelism, which provides the retrieved data to the downstream tasks faster. Therefore, RAGNMP has a smoother response time curve than SGlang and RAGCache.

\subsection{Comparison with Existing Accelerator}

\textbf{RAGNMP vs. LLM Accelerator.} We evaluate RAGNMP against AttAcc~\cite{AttAcc}, a HBM-NMP accelerator for the LLM attention layer. As shown in Figure~\ref{compareOthers}~(a), both achieve comparable performance gains. However, RAGNMP accelerates both RAG retrieval and generation, while adapting to algorithmic changes via elimination-tree scheduling and a flexible NMP design.

\textbf{RAGNMP vs. ANNs Accelerator.} As shown in Figure~\ref{compareOthers}~(b), we further compare RAGNMP with MemANNS in the retrieval phase. MemANNS employs UPMEN’s PIM-DIMM to accelerate ANNs, while RAGNMP achieves a 4.89$\times$ performance gain. This improvement arises from two factors: (1) RAGNMP’s compute units are physically closer to the DRAM bank, reducing access latency compared to MemANNS, which relies on DMA transfers; and (2) RAGNMP’s hardware is optimized for ANNs workloads, featuring DIMM-level filtering to eliminate unnecessary data movements.

\textbf{RAGNMP vs. HeterRAG.} HeterRAG~\cite{HeterRAG} is a heterogeneous NMP architecture designed for RAG, integrating both HBM- and DIMM-based memory modules. Figure~\ref{compareOthers}~(c) presents a performance comparison between RAGNMP and HeterRAG. We use the same HBM and DIMM configurations as HeterRAG to ensure a fair comparison. RAGNMP achieves 1.12$\times$ higher performance than HeterRAG. Moreover, RAGNMP focuses on generality, making it adaptable to a wide range of algorithm variants within RAG.

\subsection{Generality} \label{Adaptability}

Speculative inference~\cite{SpecDecoding} addresses the token-by-token inefficiency of traditional autoregressive decoding by using a small model to draft tokens and a large model to verify them. SpecPIM~\cite{SpecPIM} is a near-memory accelerator tailored for this workflow and is compared with RAGNMP for speculative inference. We generate elimination trees for speculative inference and map the data flow onto RAGNMP following Section~\ref{DFMapping}. As shown in Figure~\ref{spec_and_ganns}~(a), RAGNMP and SpecPIM both achieve good performance gains. This shows  RAGNMP can adapt to different model algorithms.

Graph-based ANNs are also widely used to identify the nearest features. These algorithms organize high-dimensional data into a graph structure to facilitate efficient querying. Pyramid~\cite{Pyramid} is a NMP accelerator designed for graph-based ANNS.  Figure~\ref{spec_and_ganns}~(b) shows the performance of RAGNMP compared to Pyramid. RAGNMP achieves a 1.04$\times$ performance improvement over Pyramid, demonstrating that the proposed hardware architecture in RAGNMP is well-suited for accelerating graph-based ANNs.

\begin{table}[]
\centering
\caption{The area and power of RAGNMP}
\vspace{-1em}
\begin{tabular}{|c|c|c|c|}
\hline
 &
   CU  &
  Filtering unit &
  \begin{tabular}[c]{@{}c@{}}Typical \\ DRAM chip\end{tabular} \\ \hline
Area ($mm^{2}$) &
  0.0945 &
  0.1326 &
  100 \\ \hline
Power ($mW$) &
   12.37 &
  16.84 &
  10$W$\\ \hline
\end{tabular}
\label{area}
\vspace{-1.5em}
\end{table}

\subsection{Power and Area Analysis}\label{PowerAreaAnalysis}

Table~\ref{area} summarizes the area and power density of the additional integrated hardware components. The area of a Computation Unit (CU) is 0.0945 $mm^{2}$, with a power of 12.37 $mW$. Each CU contains a 1 KB CAM, which occupies 11.9\% of the CU area with an area overhead of 0.0112 mm². 
The CU in RAGNMP only occupies 3.78\% of the bank area. The area of the filter unit at the DIMM level is 0.1326$mm^{2}$, and the power is 16.84$mW$. The power for these components is much smaller than the entire Load-Reduced DIMM (LRDIMM) power of 10$W$~\cite{DIMMining}.

\section{Conclusion}

In this paper, we propose RAGNMP, a NMP accelerator tailored for RAG. We first introduce an elimination tree variant to  simultaneously exploit task parallelism, pipelining, and data placement, simplifying NMP system design. We then present a flexible NMP architecture to enable efficient execution of diverse RAG operations. Experimental results show that RAGNMP outperforms the state-of-the-art RAG system and accelerator, while maintaining generality to various algorithms in RAG.

\section*{Acknowledgment}

We thank the anonymous reviewers for their valuable feedback, which improved this work. This research is supported by the National Research Foundation, Singapore, under its Competitive Research Program Award NRF-CRP23-2019-0003 and the Ministry of Education, Singapore, under Tier 3 grant MOE-MOET32024-0003. Bin Gao is the corresponding author.

\bibliographystyle{ACM-Reference-Format}
\bibliography{samples/refs}

\end{document}